\documentclass[12pt]{article}
\usepackage{amsmath,amssymb}

\newcommand{\bm}[1]{\mbox{\boldmath $#1$}}
\def\espaitemps{({\cal V},g)}

\def\U{\Upsilon}

\def\be{\begin{equation}}
\def\ee{\end{equation}}
\def\bea{\begin{eqnarray}}
\def\eea{\end{eqnarray}}
\def\bean{\begin{eqnarray*}}
\def\eean{\end{eqnarray*}}

\def\proof{\noindent{\em Proof.\/}\hspace{3mm}}
\def\fin{\hfill \rule{2.5mm}{2.5mm}\\ \vspace{0mm}}

\newtheorem{theorem}{Theorem}[section]

\begin{document}

\title{Tensor identities from double Hodge duals\thanks{Dedicated to the memory of S. Brian Edgar.}}
\author{Jos\'e M.M. Senovilla \\
Physics Department, University of the Basque Country EHU, \\
Apartado 644, 48080 Bilbao, Spain \\ 
and \\
EHU Quantum Center, University of the Basque Country (EHU),\\
48940 Leioa, Spain. \\
josemm.senovilla@ehu.eus}
\date{}
\maketitle
\begin{abstract}
A systematic method for deriving dimensionally dependent tensor identities by means of double Hodge dualizations is developed in arbitrary dimension and signature. Its generating identity is shown to be algebraically equivalent to the vanishing of antisymmetrizations over $n+1$ indices in $n$ dimensions. This provides an alternative realization of the classical invariant-theoretic description of polynomial tensor identities. By pairing the volume forms associated with selected antisymmetric blocks of tensor indices, one obtains explicit identities without having to anticipate their final index expressions. The method applies to products of arbitrary tensors, can be iterated to construct identities of higher degree, and yields further identities by contraction. Examples include matrix identities, a generalized Lanczos identity, the complete symmetry of the Bel--Robinson tensor in five dimensions, a quadratic identity for trace-free double $(1,2)$-forms, and a hierarchy of quadratic identities for Weyl candidates in four dimensions.
\end{abstract} 


\section{Introduction}
Tensor identities are of importance and application in many different areas in semi-Riemannian geometry, such as classifying tensor scalar invariants, or tensor concomitants; finding an appropriate basis for them; counterterms in Lagrangians; superenergy constructions; Rainich-like conditions; simplifying expressions in particular dimensions; matrix identities such as the Cayley--Hamilton theorem; and many others. See \cite{EH} and references therein.

A very important step forward in this area came with the work by Lovelock \cite{L,L1}, who realized that many known identities were in fact valid only in particular dimensions, identified them and proved some general results unifying, thereby, what hitherto seemed to be unrelated identities for quite different tensors. Such identities are called {\em dimensionally dependent identities} (DDIs). Lovelock's generic identity for dimension $n$ involved (trace-free) tensors with two fully antisymmetric sets ---with the same number $p$--- of indices, with $2p\geq n$. This was generalized by Edgar and H\"oglund \cite{EH}: if $T$ is a trace-free double $(p,q)$-form and $d\geq 0$ satisfies $d+p+q>n$, then
\[
T^{[\mu_1\dots\mu_p}{}_{[\nu_1\dots\nu_q}\,\delta^{\mu_{p+1}}_{\nu_{q+1}}\cdots\delta^{\mu_{p+d}]}_{\nu_{q+d}]}=0\, .
\]
The underlying fact is elementary: anything skew-symmetric in $n+1$ indices vanishes in $n$ dimensions. For instance, the Cayley--Hamilton theorem for an $n\times n$ matrix $A$ is $A^{\mu_1}{}_{[\mu_1}\cdots A^{\mu_n}{}_{\mu_n}\delta^{\nu}_{\tau]}=0$.

A classical and physically relevant example is the following. If $F_{\mu\nu}=F_{[\mu\nu]}$ and $T_{\mu\nu}=F_{\mu\rho}F_{\nu}{}^{\rho}-\frac14 g_{\mu\nu}F_{\rho\sigma}F^{\rho\sigma}$, then in four dimensions
\[
T_{\mu\rho}T_{\nu}{}^{\rho}=\frac14\, g_{\mu\nu}T_{\rho\sigma}T^{\rho\sigma},
\]
which is the quadratic algebraic Rainich condition \cite{R} (see \cite{PR} for its spinorial treatment, and \cite{BS1,S1} for generalizations). Similarly, any trace-free symmetric double $(2,2)$-form $C_{\alpha\beta\mu\nu}$ satisfies, if $n=4$, $C_{\alpha\mu\nu\tau}C_{\beta}{}^{\mu\nu\tau}=\frac14 g_{\alpha\beta}C_{\rho\mu\nu\tau}C^{\rho\mu\nu\tau}$.

The purpose of this paper is to develop a constructive approach to DDIs based on double Hodge duals. The key idea is that a product of dualized tensors can be expanded in different ways by pairing the volume forms associated with their antisymmetric blocks. This gives a systematic prescription for discovering identities adapted to the form structure of the tensors involved. Edgar and Wingbrant \cite{EW} emphasized the usefulness of isolating {\em fundamental} DDIs (FDDIs), from which further identities can be derived. In the present approach, a single generating identity based on the volume form plays an analogous role. Its equivalence with the standard antisymmetrization identity establishes a common algebraic foundation for both methods.

The approach developed here originated in my work on super-energy tensors \cite{S0,S} and in subsequent discussions and collaboration with S. Brian Edgar concerning the relationship between double dualization and the method of Lovelock and its generalizations \cite{EH,EW}. Edgar maintained that the identities obtained by double duals could all be derived from antisymmetrization over $n+1$ indices. Our discussions led to the question of the equivalence of the two generating identities and to several of the examples developed below. The collaboration was interrupted by his death, and I reported the main ideas and a number of these results at the meeting held in his memory in Link\"oping in 2011 \cite{talk}.

The paper is organized as follows. Section~\ref{sec:method} develops the method, Section~\ref{sec:equivalence} establishes the equivalence of the generators and relates it to classical invariant theory, Section~\ref{sec:examples} presents examples, and Section~\ref{sec:discussion} discusses the constructive features of the approach.

\section{The method}
\label{sec:method}
$\espaitemps$ denotes an $n$-dimensional semi-Riemannian manifold, that is, a differentiable manifold with metric tensor $g$ of arbitrary signature.
All arguments are pointwise, so a local choice of orientation suffices.
The alternating Levi-Civita symbols are denoted and defined by
\bean
\delta_{\mu_1\dots\mu_n}=\delta_{[\mu_1\dots\mu_n]}, \hspace{1cm}
\delta^{\mu_1\dots\mu_n}=\delta^{[\mu_1\dots\mu_n]}, \hspace{1cm}
\delta_{1\dots n}=\delta^{1\dots n}=+1,
\eean
and then the canonical volume element $n$-form $\bm{\eta}$ is given by
\bean
\eta_{\mu_1\dots\mu_n}=\eta_{[\mu_1\dots\mu_n]}\equiv
\pm \sqrt{\left|\mbox{det}\, g\right|}\, \delta_{\mu_1\dots\mu_n}
\eean
where the sign depends on the orientation.
From here one can easily deduce
\bean
\eta^{\mu_1\dots\mu_n}=\eta^{[\mu_1\dots\mu_n]}= \pm
\frac{\sqrt{\left|\mbox{det}\, g\right|}}{\mbox{det}\, g}\, 
\delta^{\mu_1\dots\mu_n}.
\eean
Therefore, one can write in general
\be
\eta_{\mu_1\dots\mu_n}\eta^{\nu_1\dots\nu_n}=
\frac{\left|\mbox{det}\, g\right|}{\mbox{det}\, g}\delta_{\mu_1\dots\mu_n}
\delta^{\nu_1\dots\nu_n}=\epsilon \delta_{\mu_1\dots\mu_n}^{\nu_1\dots\nu_n}
\label{ap:vv}
\ee
where $\epsilon\equiv$ sign$(\det g)$ is a sign depending on the signature and the
so-called Kronecker tensor of order $n$ has been defined
\bean
\delta_{\mu_1\dots\mu_n}^{\nu_1\dots\nu_n}\equiv
\delta_{\mu_1\dots\mu_n}\delta^{\nu_1\dots\nu_n}.
\eean
In fact, one can define the Kronecker tensor of any order $p\geq 1$ (including $p>n$) by means
of the following definition
\bean
\delta^{\mu_1\dots\mu_p}_{\nu_1\dots\nu_p}\equiv p! \delta^{\mu_1}_{[\nu_1}\cdots\delta^{\mu_p}_{\nu_p]}\eean
with the empty delta (order zero) defined to be $1$, so that
\bean
\delta_{\mu_1\dots\mu_p}^{\nu_1\dots\nu_p}=
\delta_{[\mu_1\dots\mu_p]}^{[\nu_1\dots\nu_p]}
\eean
and one immediately gets
\bea
\delta_{\mu_1\dots\mu_p\mu_{p+1}\dots\mu_{p+q}}^{\nu_1\dots
\nu_p\nu_{p+1}\dots\nu_{p+q}}=\frac{(p+q)!}{p!q!}
\delta_{[\mu_1\dots\mu_p}^{\nu_1\dots\nu_p}
\delta_{\mu_{p+1}\dots\mu_{p+q}]}^{\nu_{p+1}\dots\nu_{p+q}}=
\frac{(p+q)!}{p!q!}
\delta_{\mu_1\dots\mu_p}^{[\nu_1\dots\nu_p}
\delta_{\mu_{p+1}\dots\mu_{p+q}}^{\nu_{p+1}\dots\nu_{p+q}]}, \label{ap:dd}\\
\delta_{\mu_1\dots\mu_p\mu_{p+1}\dots\mu_{p+q}}^{\nu_1\dots
\nu_p\mu_{p+1}\dots\mu_{p+q}}=\frac{(n-p)!}{(n-p-q)!}\, \delta_{\mu_1\dots\mu_p}^{\nu_1\dots\nu_p},
\quad (p+q\leq n), \label{ap:cK}\\
A^{\{\Omega\}}{}_{\mu_1\dots\mu_p}=
A^{\{\Omega\}}{}_{[\mu_1\dots\mu_p]} \hspace{5mm} \Longrightarrow \hspace{5mm}
\frac{1}{p!}\delta_{\mu_1\dots\mu_p}^{\nu_1\dots\nu_p}
A^{\{\Omega\}}{}_{\nu_1\dots\nu_p}=A^{\{\Omega\}}{}_{\mu_1\dots\mu_p}
\label{ap:dA}
\eea
where $A^{\{\Omega\}}{}_{\mu_1\dots\mu_p}=
A^{\{\Omega\}}{}_{[\mu_1\dots\mu_p]}$ denotes any
tensor with an arbitrary number of indices schematically represented by
$\{\Omega\}$, plus a set of $p\leq n$ {\it completely antisymmetric} indices
$\mu_1\dots\mu_p$.

A basic operation in what follows is the standard Hodge dual, denoted by *,
and defined as follows
\be
A^{\{\Omega\}}{}_{\stackrel{*}{\mu_{p+1}\dots\mu_n}}\equiv
\frac{1}{p!}\eta_{\mu_1\dots\mu_n}A^{\{\Omega\}}{}^{\mu_1\dots\mu_p}
\label{*}
\ee
where the * is placed over the indices onto which the dual operation acts.
Observe that $A^{\{\Omega\}}{}_{\stackrel{*}{\mu_{p+1}\dots\mu_n}}=
A^{\{\Omega\}}{}_{\stackrel{*}{[\mu_{p+1}\dots\mu_n}]}$. It is easy to
prove that $**\,=\epsilon (-1)^{p(n-p)}$.

The fundamental identity which underlies all the identities we are going to derive is simply
\be
\fbox{$\displaystyle{
\delta^{\alpha_1\dots\alpha_n}_{\beta_1\dots\beta_n}\,\, \delta_{\mu_1\dots\mu_n}^{\nu_1\dots\nu_n}=
\delta^{\alpha_1\dots\alpha_n}_{\mu_1\dots\mu_n}\,\, \delta^{\nu_1\dots\nu_n}_{\beta_1\dots\beta_n} 
}$}\label{fund}
\ee
which follows immediately from the definition of $\delta^{\nu_1\dots\nu_n}_{\mu_1\dots\mu_n}$ as a product of two alternating symbols; equivalently, it expresses the two ways of pairing the four volume forms in $\eta\eta\eta\eta$ by means of (\ref{ap:vv}). This implies that we can expand pairs of duals, acting on different sets of antisymmetric indices, in several ways. And this is how identities arise. This is the idea used in \cite{S} for the Bel--Robinson tensor. 

Several very useful identities can be derived from (\ref{fund}), for example by taking traces. An especially important one is obtained by contracting $\alpha_{p+1}\dots\alpha_n$ with $\beta_{p+1}\dots\beta_n$, which produces for any $p\leq n$
$$
\delta^{\alpha_1\dots\alpha_p}_{\beta_1\dots\beta_p}\,\, \delta_{\mu_1\dots\mu_n}^{\nu_1\dots\nu_n}=
\left(\begin{array}{c} n\\ p\end{array}\right)\delta^{\alpha_1\dots\alpha_p}_{[\mu_1\dots\mu_p}\,\,
\delta_{\mu_{p+1}\dots\mu_n]\beta_1\dots\beta_p}^{\nu_{p+1}\dots\nu_n\nu_1\dots\nu_p}
$$
and contracting here $\mu_{p+1}\dots\mu_n$ with $\nu_{p+1}\dots\nu_n$:
\be
\fbox{$\displaystyle{\delta^{\alpha_1\dots\alpha_p}_{\beta_1\dots\beta_p}\,\, \delta_{\mu_1\dots\mu_p}^{\nu_1\dots\nu_p}-
\delta^{\alpha_1\dots\alpha_p}_{\mu_1\dots\mu_p}\,\, \delta^{\nu_1\dots\nu_p}_{\beta_1\dots\beta_p}=
\sum_{k=1}^p (-1)^k \left(\begin{array}{c} p\\ k\end{array}\right)^2
\delta^{[\alpha_1\dots\alpha_{p-k}}_{[\mu_1\dots\mu_{p-k}}\,\, 
\delta^{\alpha_{p-k+1}\dots\alpha_p]\nu_1\dots\nu_p}_{\mu_{p-k+1}\dots\mu_p]\beta_1\dots\beta_p} }$} \,\, . \label{fund-tr}
\ee
This formula holds for {\em all} $p=1\dots n$ and thus includes in particular the original identity (\ref{fund}). However, note that the summands on the righthand side are trivially zero for all values of $k> n-p$, so that the sum effectively terminates at $k=\min\{p,n-p\}$. Furthermore, the identity (\ref{fund-tr}) is {\em trivial} in all dimensions $n\geq 2p$ ---observe that for all values of $n\geq 2p$ the identity is always the same---because then it is simply a definition, or a decomposition, of $\delta^{\alpha_1\dots\alpha_p\nu_1\dots\nu_p}_{\mu_1\dots\mu_p\beta_1\dots\beta_p}$. For a fixed $p$, the relevant values of $n$, providing non-trivial identities, are thus $n=p,\dots ,2p-1$. Notice that (\ref{fund-tr}) can also be obtained directly,
without assuming (\ref{fund}). To see this, write the
determinant defining
$\delta^{\alpha_1\dots\alpha_p\nu_1\dots\nu_p}
_{\mu_1\dots\mu_p\beta_1\dots\beta_p}$
in four $p\times p$ blocks, multiply its upper-left block
by $(1+t)$, and expand in powers of $t$ by means of a
generalized Laplace expansion. Setting $t=-1$ and
separating the term of degree $p$ gives precisely
(\ref{fund-tr}). This observation will be used to avoid circularity
in the proof of Theorem 1.

To be more explicit, take now any tensor $A^{\{\Omega\}}{}_{\mu_1\dots\mu_p}{}_{\nu_1\dots\nu_q}$
which is completely antisymmetric in the sets $\mu_1\dots\mu_p$ and
$\nu_1\dots\nu_q$ and also has any number of other indices signalled by
$\{\Omega\}$. Then one can form the duals with respect to $\mu_1\dots\mu_p$, or
with respect to $\nu_1\dots\nu_q$, or to both. A basic identity 
concerning the dual operation is given by either of \cite{S}
\bea
A^{\{\Omega\}}{}_{\stackrel{*}{\mu_{p+1}\dots
\mu_n}}{}^{\stackrel{*}{\nu_{q+1}\dots\nu_n}}-
\frac{\epsilon}{q!}\left(\begin{array}{c} n\\ p\end{array}\right)
A^{\{\Omega\}}{}^{[\nu_1\dots\nu_p}{}_{\nu_1\dots\nu_q}
\delta^{\nu_{p+1}\dots\nu_n]}_{\mu_{p+1}\dots\mu_n} = 0 \, , \label{**1}\\
A^{\{\Omega\}}{}_{\stackrel{*}{\mu_{p+1}\dots
\mu_n}}{}^{\stackrel{*}{\nu_{q+1}\dots\nu_n}}-
\frac{\epsilon}{p!}\left(\begin{array}{c} n\\ q\end{array}\right)
A^{\{\Omega\}}{}^{\mu_1\dots\mu_p}{}_{[\mu_1\dots\mu_q}
\delta^{\nu_{q+1}\dots\nu_n}_{\mu_{q+1}\dots\mu_n]} = 0 \, , \label{**2}
\eea
which are easily proven on using (\ref{ap:vv}), (\ref{ap:dd}) and (\ref{ap:dA}). Here, as before, $\epsilon=$ sign$(\det g)$, so that $\epsilon=-1$ in the Lorentzian convention with one negative eigenvalue. Related formulas for symmetric $(p,p)$-double forms satisfying the first Bianchi identity were obtained by Labbi \cite[Theorem 4.1]{Labbi2005}, using the exterior algebra
of double forms.

The meaning of the previous identities (\ref{**1},\ref{**2}) is simply that there is always a linear relation between any double dual of a tensor, the tensor itself and its traces. (If the tensor is trace--free, then this obviously simplifies.) But then, quadratic identities for the tensor can be constructed by computing the tensor product of the selected double dual of $A$ with itself
\bea
A^{\{\Omega\}}{}^{\stackrel{*}{\alpha_{p+1}\dots
\alpha_n}}{}_{\stackrel{*}{\beta_{q+1}\dots\beta_n}}\,\,\, A^{\{\Omega '\}}{}_{\stackrel{*}{\mu_{p+1}\dots
\mu_n}}{}^{\stackrel{*}{\nu_{q+1}\dots\nu_n}}=\nonumber \\
\left[\frac{1}{q!}\left(\begin{array}{c} n\\ p\end{array}\right)\right]^2
A^{\{\Omega\}}{}_{[\beta_1\dots\beta_p}{}^{\beta_1\dots\beta_q}
\delta_{\beta_{p+1}\dots\beta_n]}^{\alpha_{p+1}\dots\alpha_n}\,\,\,
A^{\{\Omega '\}}{}^{[\nu_1\dots\nu_p}{}_{\nu_1\dots\nu_q}
\delta^{\nu_{p+1}\dots\nu_n]}_{\mu_{p+1}\dots\mu_n}\label{1}
\eea
[or a similar formula by using (\ref{**2}) for the righthand side, or even other possibilities by mixing (\ref{**1}) and (\ref{**2}) on the righthand side], and now getting rid of the duals on the lefthand side by simply expanding them {\em mixing} those of one tensor with that of the other. For instance,
\bean
A^{\{\Omega\}}{}^{\stackrel{*}{\alpha_{p+1}\dots
\alpha_n}}{}_{\stackrel{*}{\beta_{q+1}\dots\beta_n}}\,\,\, A^{\{\Omega '\}}{}_{\stackrel{*}{\mu_{p+1}\dots
\mu_n}}{}^{\stackrel{*}{\nu_{q+1}\dots\nu_n}}=\\
\frac{1}{(p!q!)^2}
\eta^{\alpha_1\dots\alpha_n}\eta_{\beta_1\dots\beta_n}\eta_{\mu_1\dots\mu_n}\eta^{\nu_1\dots\nu_n}
A^{\{\Omega\}}{}_{\alpha_1\dots\alpha_p}{}^{\beta_1\dots\beta_q}
A^{\{\Omega '\}}{}^{\mu_1\dots\mu_p}{}_{\nu_1\dots\nu_q}=\\
\frac{1}{(p!q!)^2}\delta^{\alpha_1\dots\alpha_n}_{\mu_1\dots\mu_n}
\delta^{\nu_1\dots\nu_n}_{\beta_1\dots\beta_n}
A^{\{\Omega\}}{}_{\alpha_1\dots\alpha_p}{}^{\beta_1\dots\beta_q}
A^{\{\Omega '\}}{}^{\mu_1\dots\mu_p}{}_{\nu_1\dots\nu_q}
\eean
and using (\ref{ap:dd}) and (\ref{ap:dA}) here (note that $\epsilon^2=1$) this is equal to
\be
\frac{1}{p!q!}\left(\begin{array}{c} n\\ p\end{array}\right)\left(\begin{array}{c} n\\ q\end{array}\right)
A^{\{\Omega\}}{}_{[\mu_1\dots\mu_p}{}^{\beta_1\dots\beta_q}
\delta^{\alpha_{p+1}\dots\alpha_n}_{\mu_{p+1}\dots\mu_n]}\,\,\,
A^{\{\Omega '\}}{}^{\mu_1\dots\mu_p}{}_{[\beta_1\dots\beta_q}
\delta^{\nu_{q+1}\dots\nu_n}_{\beta_{q+1}\dots\beta_n]}\label{2}
\ee
so that the equality of (\ref{1}) and (\ref{2}) provides the quadratic identity
\bea
\frac{1}{(n-p)!} A^{\{\Omega\}}{}_{[\beta_1\dots\beta_p}{}^{\beta_1\dots\beta_q}
\delta_{\beta_{p+1}\dots\beta_n]}^{\alpha_{p+1}\dots\alpha_n}\,\,\,
A^{\{\Omega '\}}{}^{[\nu_1\dots\nu_p}{}_{\nu_1\dots\nu_q}
\delta^{\nu_{p+1}\dots\nu_n]}_{\mu_{p+1}\dots\mu_n}=\nonumber\\
\frac{1}{(n-q)!} A^{\{\Omega\}}{}_{[\mu_1\dots\mu_p}{}^{\beta_1\dots\beta_q}
\delta^{\alpha_{p+1}\dots\alpha_n}_{\mu_{p+1}\dots\mu_n]}\,\,\,
A^{\{\Omega '\}}{}^{\mu_1\dots\mu_p}{}_{[\beta_1\dots\beta_q}
\delta^{\nu_{q+1}\dots\nu_n}_{\beta_{q+1}\dots\beta_n]}\, .
\label{identity1}
\eea
Observe that what we have done can be simply summarized in the use of the fundamental identity (\ref{fund}) as follows:
$$
\left(\delta^{\alpha_1\dots\alpha_n}_{\beta_1\dots\beta_n}
\delta_{\mu_1\dots\mu_n}^{\nu_1\dots\nu_n}-
\delta^{\alpha_1\dots\alpha_n}_{\mu_1\dots\mu_n}
\delta^{\nu_1\dots\nu_n}_{\beta_1\dots\beta_n} \right)A^{\{\Omega\}}{}_{\alpha_1\dots\alpha_p}{}^{\beta_1\dots\beta_q}
A^{\{\Omega '\}}{}^{\mu_1\dots\mu_p}{}_{\nu_1\dots\nu_q}=0\, .
$$
Analogously, one can obtain
\bea
A^{\{\Omega\}}{}_{[\beta_1\dots\beta_p}{}^{\beta_1\dots\beta_q}
\delta_{\beta_{p+1}\dots\beta_n]}^{\alpha_{p+1}\dots\alpha_n}\,\,\,
A^{\{\Omega '\}}{}_{[\nu_1\dots\nu_p}{}^{\nu_1\dots\nu_q}
\delta_{\nu_{p+1}\dots\nu_n]}^{\mu_{p+1}\dots\mu_n}=\nonumber\\
A^{\{\Omega\}}{}_{[\nu_1\dots\nu_p}{}^{\beta_1\dots\beta_q}
\delta^{\alpha_{p+1}\dots\alpha_n}_{\nu_{p+1}\dots\nu_n]}\,\,\,
A^{\{\Omega '\}}{}_{[\beta_1\dots\beta_p}{}^{\nu_1\dots\nu_q}
\delta^{\mu_{p+1}\dots\mu_n}_{\beta_{p+1}\dots\beta_n]}\, .
\label{identity2}
\eea
Notice that we could have used {\em two different} tensors $A$ and $B$ and by the same calculation similar generalized identities are obtained.

The identities (\ref{identity1},\ref{identity2}) are valid for arbitrary tensor fields and in arbitrary dimension. Observe that the duals can be taken over {\em any} set of skew symmetric indices. Therefore, even if a tensor has a set of (say) $p$ antisymmetric indices, one can find such identities by considering {\em any} subset of these $p$ indices as the ones to be dualized. 

The method can be used and generalized to obtain many cubic, quartic, etc., identities, by simply mixing duals or, equivalently, using (\ref{fund}) repeatedly. For example, recall that for {\em any} tensor
$A_{\nu_1\dots\nu_m}$, its indices always fall into $r$ skew-symmetric sets, called {\em blocks} \cite{S}. The number $r$, which is obviously less than or equal to $m$, is called the {\em form structure number} of $A$, see \cite{S,ES}. Let $n_{\U}$ be the rank of the $\U$-th such block, so that $n_{\U}\leq n$ for all $\U=1,\dots ,r$. Then the schematic notation $A_{[n_1]\dots [n_r]}$ can be used \cite{S}. The Hodge dual acting on the $\U$-th block can be represented, abridgedly, by either of (each of these notations is more or less convenient depending on the context) 
$$
(*_{\U} A)_{[n_1]\dots [n-n_{\U}]\dots [n_r]}\equiv A_{[n_1]\dots \stackrel{*}{[n-n_{\U}]}\dots [n_r]}\, .
$$
Then, all the double duals
$$
(*_{\U} *_{\U '} A)_{[n_1]\dots [n-n_{\U}]\dots [n-n_{\U '}]\dots [n_r]}
$$
for all possible distinct values $\U , \U ' =1,\dots ,r$, can be rewritten as a combination of the tensor $A$ and its traces by means of (\ref{**1},\ref{**2}). Dualizing the same block twice instead gives the usual Hodge-square relation. Similarly, one can deal with triple, quadruple, etc. duals, with one volume form left over when the number of duals is odd. Notice that (say) quadruple duals can be resolved in three different ways, depending on which pairs one selects to apply (\ref{**1},\ref{**2}). Now, by multiplying
$$
(*_{\U} \dots *_{\U '} A)\otimes (*_{\U ''} \dots *_{\U '''} B)
$$
and then pairing the volume forms, within and across the tensor factors, in the many possible ways to do this, one readily obtains many identities for arbitrary $A$ and $B$.

The underlying combinatorial structure can be summarized as follows. If $A_i$ and $B_i$ denote ordered blocks of $n$ indices and $\pi$ is a permutation of $m$ elements, then
\be
\prod_{i=1}^{m}\delta^{A_i}_{B_i}
 =
\prod_{i=1}^{m}\delta^{A_i}_{B_{\pi(i)}} .
\label{fund-multiple}
\ee
Indeed, a transposition of two partners is precisely (\ref{fund}), and every permutation decomposes into transpositions. This gives a systematic organization of the different pairings of $m$ upper and $m$ lower volume forms (before taking into account possible coincidences due to the symmetries of the tensors). None of these identities requires expanding the $n$-index deltas into individual products of ordinary deltas in advance.

The tensors being multiplied need not even have the same block sizes. To illustrate this, let $T^I{}_J$ and $Q^K{}_L$ be double forms of respective types $(p,q)$ and $(r,s)$, with $I,J,K,L$ of lengths $p,q,r,s$ and complementary blocks $I',J',K',L'$ of lengths $n-p,n-q,n-r,n-s$. Suppressing possible extra indices, write the double dual of $T$ as
\[
D(T)_{I'}{}^{J'}=\frac{1}{p!q!}\eta_{II'}\eta^{JJ'}T^I{}_J,
\]
and analogously for $Q$. Pairing the volume forms within each double dual or across the two factors gives
\bea
D(T)_{I'}{}^{J'}D(Q)_{K'}{}^{L'}
&=&\frac{1}{p!q!r!s!}\delta^{JJ'}_{II'}\delta^{LL'}_{KK'}T^I{}_JQ^K{}_L\nonumber\\
&=&\frac{1}{p!q!r!s!}\delta^{LL'}_{II'}\delta^{JJ'}_{KK'}T^I{}_JQ^K{}_L\, .
\label{mixed-blocks}
\eea
Thus the pairing prescription also applies directly to mixed tensor concomitants, rather than only to products of tensors with the same form structure.

\section{Equivalence with antisymmetrization, and invariant theory}
\label{sec:equivalence}
The relation between the double-dual generator (\ref{fund}) and the standard generator underlying Lovelock's identities \cite{L,L1,EH} can be established directly at the tensorial level. Each identity can be derived algebraically from the other:
\begin{theorem}
In dimension $n$, and with the Kronecker tensors of order $n$ in (\ref{fund}) understood as determinants of Kronecker deltas, 
the identity (\ref{fund}) and the obvious identity 
\be
\delta^{\alpha_1\dots\alpha_{n+1}}_{\beta_1\dots\beta_{n+1}}=0\, \label{n+1}
\ee
generate one another by tensor products, permutations, linear combinations and contractions.
\end{theorem}
\proof 
To prove that (\ref{fund}) implies (\ref{n+1}), use the abbreviated notation $A=(\alpha_1,\ldots,\alpha_n)$, $B=(\beta_1,\ldots,\beta_n)$ and let $I$ be an ordered block of $n-1$ contracted indices. In (\ref{fund}) put $\mu_1=\mu$, $\nu_1=\nu$ and contract $\mu_2,\ldots,\mu_n$ with $\nu_2,\ldots,\nu_n$. By the trace formula (\ref{ap:cK}) and expansion of $\delta^A_{\mu I}$ along the column indexed by $\mu$, followed by (\ref{ap:dA}), one obtains
\be
\delta^A_B\delta^{\nu I}_{\mu I}-\delta^A_{\mu I}\delta^{\nu I}_B
=(n-1)!\,\delta^{\nu A}_{\mu B}\, .
\label{fund-partial-trace}
\ee
The lefthand side is zero by (\ref{fund}), so (\ref{n+1}) follows. To prove the converse take the identity (\ref{fund-tr}) for $p=n$. Each term on its righthand side contains a Kronecker tensor
$\delta^{\alpha_{n-k+1}\dots\alpha_n\nu_1\dots\nu_n}_{\mu_{n-k+1}\dots\mu_n\beta_1\dots\beta_n}$ of order $n+k>n$, which vanishes due to (\ref{n+1}) and (\ref{ap:dd}). This leads to (\ref{fund}).\fin

To the best of my knowledge, the mutual algebraic derivability of the two generating identities has not previously been explicitly established in the literature on dimensionally dependent tensor identities.

A more general statement can be traced back to Weyl \cite{W}: in $n$ dimensions, all relations among the scalar products of arbitrary vectors follow from the vanishing of the determinants of scalar products of order $n+1$,
\be
\det (u_i\cdot v_j)=\delta^{\alpha_1\dots\alpha_{n+1}}_{\beta_1\dots\beta_{n+1}}\, u_{1\alpha_1}\cdots u_{(n+1)\alpha_{n+1}}\, v_1^{\beta_1}\cdots v_{n+1}^{\beta_{n+1}}=0\, ,
\ee
which is just (\ref{n+1}) contracted with vectors; see also \cite{P,G}. A modern tensorial formulation of the orthogonal second fundamental theorem is given in Theorem 4.8 of \cite{LZBrauer}; compare also the analogous statement for $GL(V)$-equivariant polynomial maps of matrix variables, Theorem 3.18 of the arXiv version in \cite{P2021}.

Classical invariant theory thus provides a common foundation for the two approaches. For polynomial tensor identities formed by tensor products, permutations and metric contractions, the DDIs follow from (\ref{n+1}) together with the prescribed linear algebraic relations on the tensors involved, such as index symmetries, the algebraic Bianchi identity or vanishing traces. Any even number of volume forms can also be eliminated using (\ref{ap:vv}). By Theorem 1, (\ref{fund}) may serve as an alternative generating identity for this class.

The equivalence is particularly useful from a constructive point of view. Knowing that an identity follows from antisymmetrization over $n+1$ indices does not tell us, in general, which indices to skew, what contractions to perform or which linear combinations to take. Double dualization provides a direct prescription: select antisymmetric blocks and compare the expressions resulting from the different possible pairings of their volume forms. The examples below illustrate how this can lead to identities that are difficult to anticipate from antisymmetrization alone.

\section{Examples}
\label{sec:examples}
\subsection{Matrices}

Of course, the simplest case is defined by single indices taken as antisymmetric sets by themselves. Then, specializing (\ref{identity1},\ref{identity2}) for $p=q=1$, and letting the second factor to be a different tensor, one derives
\bean
A^{\{\Omega\}}{}_{[\beta_1}{}^{\beta_1}
\delta_{\beta_{2}\dots\beta_n]}^{\alpha_{2}\dots\alpha_n}\,\,\,
B^{\{\Omega '\}}{}^{[\nu_1}{}_{\nu_1}
\delta^{\nu_{2}\dots\nu_n]}_{\mu_{2}\dots\mu_n}=
A^{\{\Omega\}}{}_{[\mu_1}{}^{\beta_1}
\delta^{\alpha_{2}\dots\alpha_n}_{\mu_{2}\dots\mu_n]}\,\,\,
B^{\{\Omega '\}}{}^{\mu_1}{}_{[\beta_1}
\delta^{\nu_{2}\dots\nu_n}_{\beta_{2}\dots\beta_n]}\, , \\
A^{\{\Omega\}}{}_{[\beta_1}{}^{\beta_1}
\delta_{\beta_{2}\dots\beta_n]}^{\alpha_{2}\dots\alpha_n}\,\,\,
B^{\{\Omega '\}}{}_{[\nu_1}{}^{\nu_1}
\delta_{\nu_{2}\dots\nu_n]}^{\mu_{2}\dots\mu_n}=
A^{\{\Omega\}}{}_{[\nu_1}{}^{\beta_1}
\delta^{\alpha_{2}\dots\alpha_n}_{\nu_{2}\dots\nu_n]}\,\,\,
B^{\{\Omega '\}}{}_{[\beta_1}{}^{\nu_1}
\delta^{\mu_{2}\dots\mu_n}_{\beta_{2}\dots\beta_n]}\, .
\eean
Contracting $\mu_3\dots\mu_n$ with $\nu_3\dots\nu_n$, and $\alpha_3\dots\alpha_n$ with $\beta_3\dots\beta_n$ one obtains a trivial identity if $n\geq 4$, as follows from the general comments after the identity (\ref{fund-tr}). However, for $n=2,3$ one derives non-trivial identities. These are: 
\bean
A^{\{\Omega\}}{}_{\beta}{}^{\alpha}B^{\{\Omega '\}}{}^{\nu}{}_{\mu}-
A^{\{\Omega\}}{}_{\beta}{}^{\alpha}B^{\{\Omega '\}}{}^{\sigma}{}_{\sigma}\delta_{\mu}^{\nu}-
A^{\{\Omega\}}{}_{\rho}{}^{\rho}B^{\{\Omega '\}}{}^{\nu}{}_{\mu}\delta^{\alpha}_{\beta}
+A^{\{\Omega\}}{}_{\rho}{}^{\rho}B^{\{\Omega '\}}{}^{\sigma}{}_{\sigma}\delta^{\alpha}_{\beta}\delta_{\mu}^{\nu}=\\
A^{\{\Omega\}}{}_{\mu}{}^{\nu}B^{\{\Omega '\}}{}^{\alpha}{}_{\beta}-
A^{\{\Omega\}}{}_{\rho}{}^{\nu}B^{\{\Omega '\}}{}^{\rho}{}_{\beta}\delta^{\alpha}_{\mu}-
A^{\{\Omega\}}{}_{\mu}{}^{\sigma}B^{\{\Omega '\}}{}^{\alpha}{}_{\sigma}\delta^{\nu}_{\beta}+
A^{\{\Omega\}}{}_{\rho}{}^{\sigma}B^{\{\Omega '\}}{}^{\rho}{}_{\sigma}\delta^{\alpha}_{\mu}\delta_{\beta}^{\nu}
\eean
for $n=2$, and for $n=3$
\be
\delta^{\alpha\nu\rho\sigma}_{\beta\mu\kappa\lambda}\, A^{\{\Omega\}}{}_{\rho}{}^{\kappa}B^{\{\Omega '\}}{}^{\lambda}{}_{\sigma}=0\, . \label{n=3}
\ee
The last one, when expanded, contains 24 terms and is a single antisymmetrization over $4=n+1$ indices. The case $n=2$ provides a particularly instructive contrast. For trace-free $A$ and $B$ the double-dual procedure gives
\be
A_{\beta}{}^{\alpha}B^{\nu}{}_{\mu}-A_{\mu}{}^{\nu}B^{\alpha}{}_{\beta}+A_{\rho}{}^{\nu}B^{\rho}{}_{\beta}\delta^{\alpha}_{\mu}+A_{\mu}{}^{\sigma}B^{\alpha}{}_{\sigma}\delta^{\nu}_{\beta}-A_{\rho}{}^{\sigma}B^{\rho}{}_{\sigma}\delta^{\alpha}_{\mu}\delta^{\nu}_{\beta}=0\, .\label{challenge}
\ee
This identity has the structure of a $(1,1,1,1)$-form, whereas a single contraction of Lovelock's FDDI, namely $A^{[\alpha}{}_{[\beta}\delta^{\rho]}_{\mu]}B^{\nu}{}_{\rho}=0$, has the structure of a $(2,1,1)$-form. Recovering (\ref{challenge}) from the standard generator was one of the problems investigated by Edgar in our discussions. He found that further use of the FDDIs was required and pointed out how easily their consequence (\ref{challenge}), obtained directly by double dualization, could be overlooked. Eventually, Edgar found the following combination of two contractions of Lovelock's FDDI:
\[
0=A^{[\alpha}{}_{[\beta}\delta^{\rho]}_{\mu]}
B^{\nu}{}_{\rho}
-A^{[\alpha}{}_{[\beta}\delta^{\nu]}_{\rho]}
B^{\rho}{}_{\mu}\, .
\]
Contracting $\alpha$ with $\mu$ and using that $A$ and $B$
are trace-free, one obtains in $n=2$
\[
A^{\nu}{}_{\rho}B^{\rho}{}_{\beta}
+B^{\nu}{}_{\rho}A^{\rho}{}_{\beta}
=A^{\rho}{}_{\sigma}B^{\sigma}{}_{\rho}
\delta^{\nu}_{\beta}\, ,
\]
which is the polarized Cayley--Hamilton identity.
Since both terms in Edgar's combination vanish separately,
we may interchange $A$ and $B$ in the second one to obtain
\bea
0&=&4\left(
A^{[\alpha}{}_{[\beta}\delta^{\rho]}_{\mu]}
B^{\nu}{}_{\rho}
-B^{[\alpha}{}_{[\beta}\delta^{\nu]}_{\rho]}
A^{\rho}{}_{\mu}\right)\nonumber\\
&=&A_{\beta}{}^{\alpha}B^{\nu}{}_{\mu}
-A_{\mu}{}^{\nu}B^{\alpha}{}_{\beta}
-B^{\nu}{}_{\rho}A^{\rho}{}_{\beta}\delta^{\alpha}_{\mu}
+B^{\alpha}{}_{\rho}A^{\rho}{}_{\mu}\delta^{\nu}_{\beta}\, .
\label{challenge-proof}
\eea
Using the previous contracted identity in the third term,
one recovers precisely (\ref{challenge}).\footnote{In our correspondence,
Edgar wrote that the identity \eqref{challenge} is ``a rather subtle, and easily overlooked
consequence of the Lovelock FDDI; on the other hand, it is a quite
straightforward consequence of the [double-dual basic] FDDI".
}

\subsection{Double $(1,2)$-forms}

Let $T_{\alpha\beta\gamma}=T_{\alpha[\beta\gamma]}$
be any trace-free double $(1,2)$-form. In $n=4$, using (\ref{**2}) and the trace-free property,
one obtains for its double dual 
\be
T_{\stackrel{*}{\alpha\beta\lambda}}
{}^{\stackrel{*}{\mu\nu}}
=6\epsilon\,T^{[\mu}{}_{[\alpha\beta}
\delta^{\nu]}_{\lambda]}\, .
\ee
On the other hand, expanding the duals, using (\ref{fund}) to interchange the two Kronecker tensors, and performing
the contractions by means of (\ref{ap:cK}) and (\ref{ap:dA}), one obtains
\be
T_{\stackrel{*}{\alpha\beta\lambda}}
{}^{\stackrel{*}{\mu\nu}}\,
T^{\stackrel{*}{\gamma\delta\sigma}}
{}_{\stackrel{*}{\mu\nu}}
=\delta_{\kappa\alpha\beta\lambda}^{\eta\gamma\delta\sigma}
T^{\kappa}{}_{\rho\tau}T_{\eta}{}^{\rho\tau}\, .
\ee
Comparing these two expressions and expanding the Kronecker
tensor one obtains the quadratic identity
\be
\begin{aligned}
T^{[\sigma}{}_{[\alpha\beta}T_{\lambda]}{}^{\gamma\delta]}
={}&T_{\rho[\alpha\beta}T^{\rho[\gamma\delta}
\delta_{\lambda]}^{\sigma]}
+\frac12\delta_{[\alpha\beta}^{[\gamma\delta}
T_{\lambda]\rho\tau}T^{\sigma]\rho\tau}-\frac1{18}\delta_{\alpha\beta\lambda}^{\gamma\delta\sigma}
T_{\pi\rho\tau}T^{\pi\rho\tau}\, .
\end{aligned}
\label{quadratic12}
\ee
This identity, with the structure of a double $(3,3)$-form,
relates a product with no contracted indices to products
containing contractions. It fails in general in $n=5$.
Notice that the cyclic identity $T_{[\alpha\beta\gamma]}=0$
has not been assumed. In particular, (\ref{quadratic12})
applies to the Cotton tensor, to the Lanczos potential
in its trace-free gauge, and to $\nabla_\alpha F_{\beta\gamma}$
for any source-free Maxwell field. For related
identities concerning the Lanczos potential, see \cite{EH}.

\subsection{Double (2,2)-forms: the Lanczos identity}
Let $L_{\alpha\beta\lambda\mu}=L_{[\alpha\beta][\lambda\mu]}$ be any double
$(2,2)$-form (such as the Riemann or Weyl tensors). From (\ref{**2}) one has
\be
L_{\stackrel{*}{\mu_{3}\dots\mu_n}}{}^{\stackrel{*}{\nu_{3}\dots\nu_n}}=
\epsilon\,\frac{n!}{2!(n-2)!2!}
L^{\mu_1\mu_2}{}_{[\mu_1\mu_2}
\delta_{\mu_{3}\dots\mu_n]}^{\nu_{3}\dots\nu_n}\label{ap:slanczos}
\ee
and contracting here $\mu_5\dots\mu_n$ with $\nu_5\dots\nu_n$ (if $n\geq 5$), the following identity is found
\be
-\frac{\epsilon}{(n-4)!}
L_{\stackrel{*}{\alpha\beta\rho_{5}\dots\rho_n}}
{}^{\stackrel{*}{\lambda\mu\rho_{5}\dots\rho_n}}+L^{\lambda\mu}{}_{\alpha\beta}
=4\hat{L}^{[\lambda}{}_{[\alpha}\delta^{\mu]}_{\beta]}\label{ap:glanczos}
\ee
where 
\bean
\hat{L}_{\alpha\lambda}\equiv L_{\alpha\lambda}-\frac{1}{4}\,g_{\alpha\lambda}\,
g^{\rho\sigma}L_{\rho\sigma}, \hspace{2cm} L_{\alpha\lambda}\equiv
L_{\alpha}{}^{\rho}{}_{\lambda\rho}.
\eean
Eq.\eqref{ap:glanczos} was presented in Eq.~(A.14) of \cite{S}. For the Riemann tensor, this identity was also expressed
in the language of double forms in \cite[Eq.~(44)]{Labbi2013}, see also \cite{Labbi2026}.
Notice that $\hat L$ is trace-free in dimension four, but need not be trace-free for $n>4$; the coefficient $1/4$ in its definition is independent of $n$.
Eq.(\ref{ap:glanczos}) is a generalization of the classical Lanczos identity, and provides a direct relation between the double dual of
$L_{[2][2]}$, $L_{[2][2]}$ itself and its traces. Notice that, if the
double $(2,2)$-form $L_{[2][2]}$ is traceless, then the righthand side
of (\ref{ap:glanczos}) vanishes.
The classical identity of Lanczos is for $n=4$ and simply reads
\be
-\epsilon\, L_{\stackrel{*}{\alpha\beta}}
{}^{\stackrel{*}{\lambda\mu}}+L^{\lambda\mu}{}_{\alpha\beta}
=4\hat{L}^{[\lambda}{}_{[\alpha}\delta^{\mu]}_{\beta]}.\label{ap:lanczos}
\ee
As a simple consequence, if $L$ is trace-free,
(\ref{ap:lanczos}) implies
$L_{\stackrel{*}{\alpha\beta}\stackrel{*}{\lambda\mu}}
=\epsilon L_{\lambda\mu\alpha\beta}$.
Computing the quadratic contraction of the double dual
on three indices in two different ways, by using
(\ref{ap:vv}), one readily obtains
\be
L_{\alpha\mu\nu\tau}L_{\beta}{}^{\mu\nu\tau}
+L_{\nu\tau\alpha\mu}L^{\nu\tau}{}_{\beta}{}^{\mu}
=\frac12 g_{\alpha\beta}
L_{\rho\mu\nu\tau}L^{\rho\mu\nu\tau}\, .
\label{Lquadratic}
\ee
If $L$ is symmetric or antisymmetric under interchange
of its two blocks, this reduces to the classical
quadratic identity mentioned in the Introduction. See also related quadratic identities in \cite{GO}.

Let $K_{\alpha\beta\lambda\mu}=K_{[\alpha\beta][\lambda\mu]}$ be any other double
$(2,2)$-form. Identity (\ref{identity1}) becomes
\be
K_{\alpha_1\alpha_2}{}^{[\alpha_1\alpha_2}
\delta_{\beta_{3}\dots\beta_n}^{\alpha_{3}\dots\alpha_n]}L^{\mu_1\mu_2}{}_{[\mu_1\mu_2}
\delta_{\mu_{3}\dots\mu_n]}^{\nu_{3}\dots\nu_n}=
K_{[\mu_1\mu_2}{}^{\beta_1\beta_2}\delta_{\mu_{3}\dots\mu_n]}^{\alpha_{3}\dots\alpha_n}
L^{\mu_1\mu_2}{}_{[\beta_1\beta_2}
\delta_{\beta_{3}\dots\beta_n]}^{\nu_{3}\dots\nu_n}\, .
\ee
Specializing to $n=4$ one gets
$$
K_{\alpha_1\alpha_2}{}^{[\alpha_1\alpha_2}
\delta_{\beta_{3}\beta_4}^{\alpha_{3}\alpha_4]}L^{\mu_1\mu_2}{}_{[\mu_1\mu_2}
\delta_{\mu_{3}\mu_4]}^{\nu_{3}\nu_4}=
K_{[\mu_1\mu_2}{}^{\beta_1\beta_2}\delta_{\mu_{3}\mu_4]}^{\alpha_{3}\alpha_4}
L^{\mu_1\mu_2}{}_{[\beta_1\beta_2}
\delta_{\beta_{3}\beta_4]}^{\nu_{3}\nu_4}
$$
and assuming further that both $K$ and $L$ are trace-free
\be
K_{\beta_3\beta_4}{}^{\alpha_3\alpha_4}L^{\nu_3\nu_4}{}_{\mu_3\mu_4}=9\,
K_{[\mu_1\mu_2}{}^{\beta_1\beta_2}\delta_{\mu_{3}\mu_4]}^{\alpha_{3}\alpha_4}
L^{\mu_1\mu_2}{}_{[\beta_1\beta_2}
\delta_{\beta_{3}\beta_4]}^{\nu_{3}\nu_4}\, .\label{KL}
\ee
Observe that all indices are free on the lefthand side.

\subsection{Weyl candidates in four dimensions}
If $K=L=C$ is a trace-free symmetric double $(2,2)$-form (in particular, a Weyl candidate if the first Bianchi identity is also satisfied), (\ref{KL}) reads
\be
C_{\beta_3\beta_4}{}^{\alpha_3\alpha_4}C^{\nu_3\nu_4}{}_{\mu_3\mu_4}=9\,
C_{[\mu_1\mu_2}{}^{\beta_1\beta_2}\delta_{\mu_{3}\mu_4]}^{\alpha_{3}\alpha_4}
C^{\mu_1\mu_2}{}_{[\beta_1\beta_2}
\delta_{\beta_{3}\beta_4]}^{\nu_{3}\nu_4}\, .\label{CC8}
\ee
When the righthand side is expanded, the term without contractions cancels the lefthand side, so that (\ref{CC8}) is an identity with eight free indices among terms containing contracted indices only.
Explicitly, raising the free pair $(\beta_3,\beta_4)$, lowering the free pair $(\nu_3,\nu_4)$, and relabelling $(\mu_3,\mu_4)$, $(\alpha_3,\alpha_4)$, $(\beta_3,\beta_4)$ and $(\nu_3,\nu_4)$ as $(\alpha,\beta)$, $(\gamma,\delta)$, $(\rho,\sigma)$ and $(\lambda,\mu)$, respectively, for $n=4$,
\bea
4C_{\alpha\beta\epsilon[\lambda}C^{\gamma\delta\epsilon[\sigma}\delta^{\rho]}_{\mu]}
-4\,\delta_{[\alpha}^{[\gamma}C^{\delta]\epsilon\rho\sigma}C_{\beta]\epsilon\lambda\mu}
+16\,\delta_{[\alpha}^{[\gamma}C^{\delta]\epsilon\nu\sigma}C_{\beta]\epsilon\nu\mu}\delta^{\rho]}_{\lambda]}
\nonumber\\
+\frac14\,\delta_{\alpha\beta}^{\gamma\delta}\,\delta^{\rho\sigma}_{\lambda\mu}\,C_{\pi\tau\nu\epsilon}C^{\pi\tau\nu\epsilon}
+2\,\delta_{\alpha\beta}^{\gamma\delta}\left(C_{\tau\nu\epsilon[\lambda}C^{\tau\nu\epsilon[\sigma}\delta^{\rho]}_{\mu]}
+\frac14 C_{\nu\epsilon\lambda\mu}C^{\nu\epsilon\rho\sigma}\right)\nonumber\\
-2\,\delta^{\rho\sigma}_{\lambda\mu}\left(\delta_{[\alpha}^{[\gamma}C_{\beta]\tau\nu\epsilon}C^{\delta]\tau\nu\epsilon}
-\frac14 C_{\alpha\beta\nu\epsilon}C^{\gamma\delta\nu\epsilon}\right)=0\, ,\label{long}
\eea
where the free indices are $\alpha\beta\gamma\delta\lambda\mu\rho\sigma$.

In fact, (\ref{long}) gives rise by contractions to a hierarchy
of identities. Contracting $\rho$ with $\mu$ in (\ref{long})
one obtains
\be
\begin{aligned}
0={}&
2C_{\alpha\beta\lambda\epsilon}C^{\gamma\delta\sigma\epsilon}
-4\delta_{[\alpha}^{[\gamma}
C^{\delta]\epsilon\sigma\tau}C_{\beta]\epsilon\lambda\tau}
\\
&-\frac12 C_{\alpha\beta\epsilon\tau}
C^{\gamma\delta\epsilon\tau}\delta^\sigma_\lambda
-\frac14\delta_{\alpha\beta}^{\gamma\delta}
\delta^\sigma_\lambda C_{\pi\tau\nu\epsilon}C^{\pi\tau\nu\epsilon}
\\
&+2\delta_{[\alpha}^{[\gamma}
C_{\beta]\pi\tau\nu}C^{\delta]\pi\tau\nu}\delta^\sigma_\lambda
+\frac12\delta_{\alpha\beta}^{\gamma\delta}
C_{\lambda\pi\tau\nu}C^{\sigma\pi\tau\nu}\, .
\end{aligned}
\label{long-trace}
\ee
Taking the trace over $\lambda,\sigma$ yields
\[
4\delta_{[\alpha}^{[\gamma}
C_{\beta]\pi\tau\nu}C^{\delta]\pi\tau\nu}
-\frac12\delta_{\alpha\beta}^{\gamma\delta}
C_{\pi\tau\nu\epsilon}C^{\pi\tau\nu\epsilon}=0\, .
\]
Contracting $\alpha$ with $\gamma$ one immediately recovers
the classical identity
\be
C_{\beta\mu\nu\tau}C^{\delta\mu\nu\tau}
=\frac14\delta_\beta^\delta
C_{\pi\tau\nu\epsilon}C^{\pi\tau\nu\epsilon}\, .
\label{weyl2}
\ee
Substituting (\ref{weyl2}) back into (\ref{long-trace})
one obtains the following identity with six free indices
in $n=4$:
\be
\begin{aligned}
C_{\alpha\beta\lambda\rho}C^{\gamma\delta\sigma\rho}
={}&\frac14 C_{\alpha\beta\rho\tau}C^{\gamma\delta\rho\tau}
\delta^\sigma_\lambda
+2\delta^{[\gamma}_{[\alpha}
C^{\delta]\rho\sigma\tau}C_{\beta]\rho\lambda\tau}
\\
&-\frac1{16}\delta^{\gamma\delta}_{\alpha\beta}
\delta^\sigma_\lambda
C_{\pi\tau\nu\rho}C^{\pi\tau\nu\rho}\, .
\end{aligned}
\label{weyl}
\ee
This has six free indices, the structure of a symmetric quadruple (2,2,1,1)-form, and only one contracted index in the main term. It holds in $n=4$ and fails for generic Weyl candidates in $n=5$. The preceding calculation establishes (\ref{weyl}) and (\ref{weyl2}) from (\ref{CC8}), without having to assume (\ref{weyl2}) as an independent identity. Moreover, tracing (\ref{weyl}) over $\lambda,\sigma$ gives a relation equivalent to that obtained by tracing (\ref{long-trace}) over these indices, so (\ref{weyl2}) also follows from (\ref{weyl}). These identities illustrate how a single compact product identity organizes a hierarchy with eight, six and two free indices. By Theorem 1, they can also be derived by antisymmetrizing over five indices although, as in the case of \eqref{challenge},  a direct contraction of $C_{[\alpha\beta}{}^{[\gamma\delta}\delta^{\epsilon]}_{\lambda]}=0$ with a second Weyl tensor does not immediately reveal (\ref{weyl}).

\subsection{The Bel--Robinson tensor}
The Bel--Robinson tensor, one of the main motivations for the double-dual approach \cite{S0,S}, is given in $n$ dimensions by
\bea
{\cal T}_{\alpha\beta\lambda\mu}\equiv C_{\alpha\rho\lambda\sigma}C_{\beta}{}^{\rho}{}_{\mu}{}^{\sigma}+C_{\alpha\rho\mu\sigma}C_{\beta}{}^{\rho}{}_{\lambda}{}^{\sigma}
-\frac12 g_{\alpha\beta}C_{\rho\tau\lambda\sigma}C^{\rho\tau}{}_{\mu}{}^{\sigma}\nonumber\\
-\frac12 g_{\lambda\mu}C_{\alpha\rho\sigma\tau}C_{\beta}{}^{\rho\sigma\tau}
+\frac18 g_{\alpha\beta}g_{\lambda\mu}C_{\rho\tau\sigma\nu}C^{\rho\tau\sigma\nu}\, , \label{BR}
\eea
with the symmetries ${\cal T}_{\alpha\beta\lambda\mu}={\cal T}_{(\alpha\beta)(\lambda\mu)}={\cal T}_{\lambda\mu\alpha\beta}$. In \cite[Proposition 6.3]{S}, I proved by means of double duals that it is completely symmetric for $n=4$ and $n=5$, but not in general for $n>5$. For $n=5$, computing $C^{*}{}^{*}C^{*}{}^{*}$ in two different ways leads precisely to ${\cal T}_{\alpha\beta\lambda\mu}-{\cal T}_{\alpha\lambda\beta\mu}=0$. This is an instance of the pairing prescription developed in Section~\ref{sec:method}.

The complete symmetry of ${\cal T}$ in $n=4,5$ was subsequently re-derived in \cite{EH} and \cite{EW} by contracting with $C$ the FDDI
\[
C^{[\mu\nu}{}_{[\tau\gamma}\delta^{\rho}_{\sigma}\delta^{\lambda]}_{\kappa]}=0 \qquad (n\leq 5).
\]
The two derivations provide a concrete illustration of the complementarity of the methods: double dualization led to the complete symmetry without the need to identify the relevant contracted antisymmetrization beforehand, while the latter supplies a concise alternative proof.

\section{Discussion}
\label{sec:discussion}
Double dualization provides a systematic way of constructing DDIs in arbitrary dimension and signature. Its starting point is the freedom to pair the volume forms associated with different dualizations of the tensor factors. The fundamental identity (\ref{fund}), its equivalent formulation in Theorem 1, and the explicit formulas developed above place this procedure within the general algebraic framework of DDIs.

The form structure of a tensor guides the choice of blocks to dualize. The identities (\ref{identity1}) and (\ref{identity2}) provide closed expressions for arbitrary $n$, $p$ and $q$, and the mixed-block formula (\ref{mixed-blocks}) extends the procedure to different tensors. By iterating the pairing rule (\ref{fund-multiple}) one can construct identities of higher degree. Moreover, once an identity has been obtained, contraction gives further identities of lower rank. The example (\ref{CC8})--(\ref{weyl2}) illustrates this feature particularly well: the six-index relation and the classical two-index quadratic Weyl identity arise from a common eight-index identity.

The examples also demonstrate the complementary constructive roles of the two generators. Some double-dual identities admit an immediate interpretation as antisymmetrizations over $n+1$ indices, as in (\ref{n=3}), whereas others, such as (\ref{challenge}) and (\ref{weyl}), emerge naturally from the choice of blocks to be dualized. Modern computer algebra offers systematic procedures based on over-antisymmetrization and linear algebra (see, e.g., \cite{N}). The present approach offers structured expressions in terms of the tensor blocks themselves and may thus be useful both for analytical calculations and for organizing computer-assisted searches for DDIs.

A related approach to the construction of DDIs, based on
cofactor transformations of symmetric double forms satisfying
the first Bianchi identity, was developed by Labbi
\cite{Labbi2013}. The method presented here relies instead
on the different possible pairings of volume forms and
applies to arbitrary tensor block structures. Quadratic identities based on Hodge duality have also been studied in four-dimensional Lorentzian geometry by Goulart and Ottoni \cite{GO}. 
Herein, the formulas (\ref{identity1},\ref{identity2}) and (\ref{mixed-blocks}) are formulated for arbitrary dimension and block sizes.

The algebraic equivalence of the generating identities therefore allows one to choose between different constructions according to the particular problem at hand. In this sense the double-dual approach provides a natural and fruitful complement to the standard antisymmetrization method: it organizes the discovery of tensor identities around the intrinsic form structure of the tensors involved, leading to identities that, as Edgar remarked, are ``easily overlooked". 

\section*{Acknowledgements}
I am deeply indebted to the late S. Brian Edgar, sorely missed,  for many years of friendship and discussions, and for the collaboration from which much of this note arose.


\begin{thebibliography}{99}
\bibitem{BS1} Bergqvist G. and Senovilla J.M.M., ``Null cone 
preserving maps, causal tensors and algebraic Rainich theory",
{\it Class. Quantum Grav.} {\bf 18}, 5299-5325, (2001)
\bibitem{EH} Edgar, S.B. and H\"oglund, A. ``Dimensionally dependent tensor identities by double antisymmetrization" {\it J. Math. Phys.} {\bf 43} 659-677 (2002)
\bibitem{EW} Edgar, S.B. and Wingbrant, O., ``Old and new results for superenergy tensors from dimensionally dependent tensor identities", {\it J. Math. Phys.} {\bf 44}, 6140 (2003), gr-qc/0304099
\bibitem{ES} Edgar, S.B. and Senovilla, J.M.M., ``A weighted de Rham operator acting on arbitrary tensor fields and their local potentials" {\it J. Geom. Phys.} {\bf 56} 2135-2162 (2006)
\bibitem{GO} Goulart, E. and Ottoni, J.E., ``Remarks on the algebraic structure of (2,2) double forms'', {\it Int. J. Geom. Methods Mod. Phys.} {\bf 22}, 2550053 (2025), arXiv:2311.14879.
\bibitem{G} Gover, A.R., ``The algebra of orthogonal group invariants", unpublished preprint, Queensland University of Technology (1997)
\bibitem{Labbi2005}
Labbi, M.L., ``Double forms, curvature structures and
the $(p,q)$-curvatures'',
{\it Trans. Amer. Math. Soc.} {\bf 357},
3971--3992 (2005), arXiv:math/0404081.
\bibitem{Labbi2013}
Labbi, M.L., ``On some algebraic identities and the
exterior product of double forms'',
{\it Archivum Mathematicum} {\bf 49},
241--271 (2013), arXiv:1112.1346.
\bibitem{Labbi2026}
Labbi, M.L., ``Generalized Double Duals of the Riemann
Tensor in Geometry and Gravity'',
arXiv:2601.02742 (2026).
\bibitem{LZBrauer} Lehrer, G.I. and Zhang, R.B., ``The Brauer category and invariant theory", {\it J. Eur. Math. Soc.} {\bf 17}, 2311--2351 (2015), arXiv:1207.5889.
\bibitem{L} Lovelock, D., ``The Lanczos identity and its generalisations" {\it Atti Accad. Naz. Lincei (VIII)} {\bf 42} 187-194 (1967)
\bibitem{L1} Lovelock, D., ``Dimensionally dependent identities" {\it Proc. Cambridge Phil. Soc.} {\bf 68} 345-350 (1970).
\bibitem{N} Nutma, T., ``xTras: A field-theory inspired xAct package for Mathematica", {\it Comput. Phys. Commun.} {\bf 185}, 1719-1738 (2014)
\bibitem{PR} Penrose R. and Rindler W., ``Spinors and spacetime", 
vols.1-2, Cambridge University Press, Cambridge (1986)
\bibitem{P} Procesi, C., ``The invariant theory of $n\times n$ matrices", {\it Adv. Math.} {\bf 19}, 306 (1976)
\bibitem{P2021} Procesi, C., ``Tensor fundamental theorems of invariant theory'',
in {\it Amitsur Centennial Symposium}, Contemp. Math. {\bf 800},
Amer. Math. Soc. (2024), pp:239--270, doi: 10.1090/conm/800/16060 (arXiv:2011.10820v3)
\bibitem{R} Rainich, G.Y., ``Electrodynamics in the general relativity theory'',
{\it Trans. Amer. Math. Soc.} {\bf 27}, 106--136 (1925)
\bibitem{S0} Senovilla, J.M.M., ``Remarks on superenergy tensors" in {\it Relativity and Gravitation in General: Proceedings of the Spanish Relativity Meeting in Honour of the 65th Birthday of Llu\'{\i}s Bel},
Mart\'{\i}n, J., Ruiz, E.,Atrio, F., and Molina, A. eds. (World Scientific, Singapore, 1999), pp.175-182.
For a related online version see {\tt http://xxx.lanl.gov/abs/gr-qc/9901019}
\bibitem{S} Senovilla, J.M.M., ``Super-energy tensors", {\it Class. Quantum Grav.} {\bf 17}, 2799-2842 (2000). For a related, longer, online version, see {\tt http://xxx.lanl.gov/abs/gr-qc/9906087}
\bibitem{S1} Senovilla, J.M.M., ``General Electric-Magnetic decomposition of fields, positivity and Rainich-like conditions", in {\it Reference Frames and Gravitomagnetism}, Pascual-S\'anchez, J.F., Flor\'{\i}a, L., San Miguel, A., and Vicente F., eds. (World Scientific, Singapore, 2001), pp.145-164.
For a related online version see {\tt http://xxx.lanl.gov/abs/gr-qc/0010095}
\bibitem{talk}
Senovilla, J.M.M., ``A systematic approach to tensor identities'',
talk at the GRSweden Meeting in memory of S.~Brian Edgar,
Link\"oping University, Sweden, 19 May 2011.
Slides available at: https://doi.org/10.5281/zenodo.25655093
\bibitem{W} Weyl, H., {\it The Classical Groups}, Princeton University Press (1939)

\end{thebibliography}
\end{document}